\documentclass[aps,prx,10pt,twocolumn,superscriptaddress,nofootinbib]{revtex4-2}
\usepackage[utf8]{inputenc}
\usepackage[T1]{fontenc}
\usepackage{lmodern}
\usepackage{amsmath,amssymb}
\usepackage{booktabs}
\usepackage{xcolor}
\usepackage[hidelinks]{hyperref}
\usepackage{etoolbox}
\usepackage{graphicx}
\pretocmd{\paragraph}{\medskip}{}{}

\begin{document}

\title{\texorpdfstring{No free lunch: what Willow's error-correction data\\ teach about scaling}{No free lunch: what Willow's error-correction data teach about scaling}}

\author{Amit Hagar}
\affiliation{Indiana University, Bloomington, Indiana 47405, USA}

\date{December 29, 2026}

\begin{abstract}
I reanalyze three public records of error-correction runs on Google Quantum AI's Willow processors for guidance on how to build larger machines. All three runs protect idle qubits with a stream of microwave pulses (dynamical decoupling). The records show two problems that to my knowledge are still absent from resource estimates for transmon-based active quantum error correction: first, decoupling draws cooling power, its heat alone limits one refrigerator to far fewer logical qubits than those estimated to be required by factoring; second, the same check (running the same circuit on the same qubits) fails more often if the code around it is larger. Google expects this rise in physical error rate to saturate, but the rise, which appears in all three records, survives calibration by reinforcement learning on one side of the chip and shows no saturation up to 97 qubits. If it continues, enlarging the code stops lowering the logical error within the code distances used by estimates for factoring. I propose a simple rule for that limit from two measured numbers. Both problems can be studied on present and near-future hardware, and the paper lists measurements that would locate their causes.\end{abstract}

\maketitle

\section{Introduction}

Fault-tolerant quantum computing rests on an assumption about noise. The threshold theorem promises that the logical error falls exponentially with the size of the code, provided that the physical errors are weakly correlated in space and in time and that their rate stays below a threshold at every size of the machine. Simulations of decoders and resource estimates both take this assumption for granted, in the stronger form of a physical error rate that is constant at every size. The experiments that could test it are the same experiments that demonstrate error correction, because every round of a code produces a record of the place and time of each failed check.

Google Quantum AI has published three such records in full. The first accompanies the demonstration of a surface code below threshold \cite{google2025below,zenodoBelow}; it includes a distance-29 repetition code run for 1{,}000 rounds per shot. The second accompanies a study of temporally correlated noise in stability experiments on a 105-qubit Willow processor \cite{eickbusch2026,zenodoStability}. The third accompanies a method of calibration by reinforcement learning \cite{sivak2026,zenodoRL}; it contains memory runs of the surface code under two calibrations. Each paper analyzes the data for the purpose of its experiment: the logical error rate and its suppression with distance, the correlations in time, and the gain from the new calibration, respectively.

The data also show departures of the noise from the assumption, and many of them are already on the public record. Google reports that the detection probability rises with the size of the code \cite{google2025below}. It reports that leakage produces correlated failures over ten or so rounds \cite{eickbusch2026}, and that rare bursts, about one per hour, limit the logical error of the repetition code \cite{google2025below}. Independent analyses of the same archives have found correlations between detectors across the width of the chip, a drift of the total noise by several percent over hours, long episodes on pairs of neighboring detectors, and more bursts than Google's own count \cite{arms2025,baral2026}. 

These departures also decide the scaling of error correction. A correlation between distant qubits, an error rate that rises with the size of the patch, and a correlation in time that lasts longer than the decoder's window each raise the logical error in a way that is absent from the standard noise model. Appendices~\ref{sec:space} and~\ref{sec:time} confirm the reported findings on the first two archives and add two: the correlation between distant checks appears in a code whose data qubits are in a product state, and a part of the drift is common to the whole code.

The three experiments on Willow have one more feature in common. In every run Google Quantum AI applied dynamical decoupling \cite{viola1998,viola1999} to the idle qubits, to suppress slow dephasing and crosstalk, whether shared among qubits or local to one. The method is legitimate, but it comes with a price. A recent study on IBM processors shows its effect on a surface code: it suppresses coherent crosstalk and non-Markovian dephasing during idle periods, and a claim of subthreshold scaling that leaves optimized decoupling out of the comparison can be spurious \cite{vezvaee2026}. Google's use of it is consistent with that result, and the two together support the conjecture that the well behaved noise in these records depends on it. Decoupling also consumes physical resources, yet these appear neither in the reported error budgets nor in the resource estimates of error suppression \cite{hagarWatt}.\footnote{The other prominent demonstration below threshold, on an array of neutral atoms, also applies decoupling throughout its circuits, with a global $\pi$ pulse at each move of the atoms, and reports its coherence time as dependent on the decoupling sequence \cite{bluvstein2025}. There the resource is laser power, not cooling power, and the paper does not report it either.}

The aim of this paper is practical. Classical hardware scaled by studying its own faults. The end of the scaling rules of Ref.~\cite{dennard1974}, which stopped the rise of clock speeds, the wiring limits described by Rent's rule \cite{landman1971}, and the soft errors that radiation caused in early memories \cite{may1979} were each found by close analysis of the machines of their day, and each changed the design of the next ones. With the correlations in space and in time admitted by Google and by others, the paper asks what the noise in these records teaches about building a larger machine: what it takes to keep the noise well behaved, and what else stands in the way of scaling. It finds two problems, and for each it names the measurements that would locate its cause: decoupling consumes cooling power, which further complicates scaling architecture, and the error of a check rises with the size of the code. A simple rule, Eq.~(\ref{eq:design}), gives the code distance at which the rise in physical error rate stops the fall of the logical error. The rule depends on two measured quantities, and a new design can change them to enlarge this distance.

Section~\ref{sec:dd} estimates the cooling power that decoupling draws and the power needed for each further decade of suppressed logical error. Section~\ref{sec:size} measures the error rate that rises with the size of the code. Section~\ref{sec:discussion} shows how the two problems make each other worse, states the limits of the analysis, and lists the measurements that would locate the causes. Appendix~\ref{sec:data} describes the data and the statistics. Appendices~\ref{sec:space} and~\ref{sec:time} report the correlations that remain under decoupling, in space and in time. Appendix~\ref{sec:driftbursts} treats the drift, the bursts and calibration, Appendix~\ref{sec:sizedata} gives the figures behind the size effect, and Appendix~\ref{sec:remedies} reviews the published cooling limits and the remedies other than links.

\section{The cooling cost of decoupling}\label{sec:dd}

Decoupling keeps the errors of idle qubits low enough to use them: in Ref.~\cite{eickbusch2026} the idle error under decoupling still averages 1.115\% per cycle, against 0.454\% for a cycle of two-qubit gates (Table~S1 of its Supplementary Material). In that paper's combined error budget idling is the largest component beside the two-qubit gates, at 31\% against 54\% (Section~III). Decoupling is also a stream of microwave pulses, and each pulse deposits heat in the refrigerator. The error budgets do not count this heat. I estimate it here.

\paragraph*{Pulses.} Google's published circuits state the number of pulses for each qubit \cite{zenodoStability}. In every cycle of the stability and memory circuits a data qubit receives two Hadamard gates, one echo $X$ gate between the two middle layers of two-qubit gates, and one echo $Y$ gate during the readout of the measure qubits. A measure qubit receives two Hadamard gates and the echo $X$ gate.\footnote{Google describes the $X$ gates as ``echo'' or ``dynamical decoupling'' gates added to all qubits, in the caption of the circuit figure of its Supplementary Information (Fig.~S21) \cite{google2025below}.} An echo is a $\pi$ pulse. A Hadamard needs one $\pi/2$ pulse together with shifts of the phase reference, which take no energy \cite{mckay2017}. At the same length a $\pi/2$ pulse has half the amplitude of a $\pi$ pulse and a quarter of its energy. Decoupling then accounts for 80\% of the single-qubit drive energy on a data qubit, 67\% on a measure qubit, and 75\% over a whole patch. Three quarters of the heat that single-qubit control deposits in the refrigerator comes from pulses that perform no gate of the code.

\paragraph*{Inputs.} A $\pi$ pulse on a transmon, 20~ns long with a Gaussian envelope and a peak power of $-66$~dBm, delivers an average of about $-71$~dBm at the chip \cite{krinner2019}, or $1.6\times10^{-18}$~J. A pulse leaves the room-temperature electronics about a million times stronger than its strength at the chip. Attenuators at the cold stages of the refrigerator absorb the difference and turn it into heat. The heat left at a stage is the pulse energy at the chip multiplied by the attenuation below that stage. The result depends on the division of the attenuation between the stages, and Google has not published it for the Willow processors. The wiring diagram that it published for the Sycamore processor shows 20~dB at the 3~K stage and 20~dB at the mixing chamber on each drive line, followed by infrared filters, and no attenuator between those two stages \cite{arute2019}. 

I use two divisions, both taken from Ref.~\cite{krinner2019}. Division A, the one which that reference adopts, places 20~dB at each of the 4~K, cold-plate and mixing-chamber stages. Division B places 20~dB at 4~K, 10~dB at the still, 10~dB at the cold plate and 20~dB at the mixing chamber. It lowers the heat at the cold plate tenfold, and it doubles the thermal noise that reaches the chip. A $\pi$ pulse leaves $1.6\times10^{-16}$~J at the mixing chamber in both. At the cold plate it leaves $1.6\times10^{-14}$~J in division A and $1.4\times10^{-15}$~J in division B. The refrigerator of that reference, built for processors of 50 to 150 qubits, has cooling powers of 19~$\mu$W at the mixing chamber at 20~mK, 200~$\mu$W at the cold plate at 140~mK and 1.5~W at 4~K \cite{krinner2019}. I call it the reference refrigerator. For comparison I use the largest model considered in a recent thermal study, with estimated cooling powers of 90~$\mu$W, 3~mW and 6~W at the same stages \cite{shresthamali2026}. The cycle on Willow is 1.1~$\mu$s. The estimate applies to transmons that are driven through attenuated microwave lines. Other platforms deliver their control by other means and may need less cooling power, so the estimate does not apply to them.

\begin{table}[t]
\centering
\setlength{\tabcolsep}{2pt}\small
\begin{tabular}{lcc}
\toprule
 & A & B\\
\midrule
Limiting stage & cold plate & mixing chamber\\
Share of a refrigerator: & & \\
\quad one logical qubit, $d=19$ & 7.7\% & 0.8\%\\
\quad one logical qubit, $d=25$ & 13\% & 1.4\%\\
\quad 105 qubits, $d=7$ & 1.0\% & 0.11\%\\
Logical qubits per refrigerator: & & \\
\quad $d=19$ & 13 & 123\\
\quad $d=25$ & 7.5 & 71\\
\quad $d=25$, larger refrigerator & 112 & 336\\
Physical qubits per refrigerator & 9{,}000 & 90{,}000\\
Refrigerators for factoring & 96 & 10\\
\bottomrule
\end{tabular}
\caption{Heat of the decoupling pulses alone, as a share of the cooling power of the reference refrigerator, for divisions A and B of the attenuation. One row gives the larger refrigerator. The limiting stage is the first stage to run out of cooling power. Each data qubit receives two echo pulses in each cycle and each measure qubit one, as in the published circuits. The factoring machine is that of Ref.~\cite{gidney2025}.}
\label{tab:dd}
\end{table}

\paragraph*{One refrigerator.} The decoupling heat goes unnoticed today because on the 105-qubit processor at distance 7 it is 0.1 to 1.0\% of one refrigerator. At the scale of a useful machine the same heat sets the size: decoupling alone uses all the cooling power of the reference refrigerator at 7 to 71 logical qubits of distance 25, and at 13 to 123 of distance 19, before counting any gate, readout, reset or flux pulse (Table~\ref{tab:dd}). On the larger refrigerator the figure is 110 to 340 at distance 25. The most recent estimate for factoring a 2048-bit RSA integer uses 1{,}537 logical qubits on 897{,}864 physical qubits \cite{gidney2025}. With half of them taken as data qubits, their decoupling needs the cooling power of 10 to 96 reference refrigerators. In physical qubits the limit is about 9{,}000 to 90{,}000 per refrigerator. This is more than present wiring allows, so the limit applies once lines are shared among qubits, and it applies to any arrangement of the lines. The gate pulses add a third to each figure.

The two divisions differ by a factor of ten, which is set by wiring known only to the builder. With the Sycamore wiring the mixing chamber is the limiting stage, as in division B, and the limit is at most the 90{,}000 qubits of that division, less the share of each pulse that the infrared filters absorb. The conclusion holds for both. In the favorable division the factoring machine still needs ten reference refrigerators for its decoupling alone, or more than two of the larger ones, and every gate, readout and reset pulse adds to that number. Whichever division its builder chose, one refrigerator is too small for the machine.\footnote{The largest dilution refrigerator reported is a proof of concept that holds up to six dilution units and provides close to 10~mW at 100~mK \cite{goldeneye2022}, about three times the larger model used here. Its cooling power at 20~mK is not published. If that power scales with the power at 100~mK, the decoupling of the factoring machine alone would take more than half of its mixing chamber in the favorable division.} Google's latest attack design already spreads one computation over many machines: it recovers an elliptic-curve key on 13 machines joined by a quantum network, or on 37 joined by classical links, each with 1{,}457 logical qubits \cite{khattar2026}. The design divides the computation to shorten it, says nothing of refrigerators, and notes that quantum links between superconducting machines remain an unsolved problem. By Table~\ref{tab:dd}, each of these machines would itself need several refrigerators. Reference~\cite{krinner2019} itself finds the same two stages to be the limiting ones: in its projection to about a thousand qubits, with the cables optimized, the active load of the drive lines dominates at the cold plate and at the mixing chamber. Running the two stages warmer, at 30~mK and 200~mK, doubles their cooling power and at most halves these counts, but it raises the thermal noise that reaches the qubits.

\paragraph*{Scaling.} The heat grows in proportion to the number of qubits, and a refrigerator has a fixed cooling power. Each refrigerator can cool only a limited number of qubits, so a larger machine must be divided among several. The heat per logical operation grows faster than linearly, because an operation at distance $d$ keeps $d^{2}$ qubits idle or decoupled for about $d$ cycles, and because qubits wait on the decoder, whose latency of 63~$\mu$s at distance 5 is 57 cycles \cite{google2025below}.

\paragraph*{Watts per decade.} The suppression factor gives the fall of the logical error with each step of distance. It says nothing about the resources that each step consumes. Decoupling is one example: every added qubit brings its own stream of pulses, so each further factor of ten in the logical error takes a definite amount of cooling power. The measure that includes both the gain and its cost is the power spent per decade of suppressed logical error, a decade being one factor of ten \cite{hagarWatt}.\footnote{An energy accounting that includes decoupling exists for spin qubits \cite{spinenergy2026}. Its aim is to compare the energy of a fault-tolerant quantum computation with that of a classical one, and it gives the energy as a function of code distance. It does not express that energy per decade of suppressed logical error, which is the sense of scaling used here.}

\begin{figure}[t]
\includegraphics[width=\columnwidth]{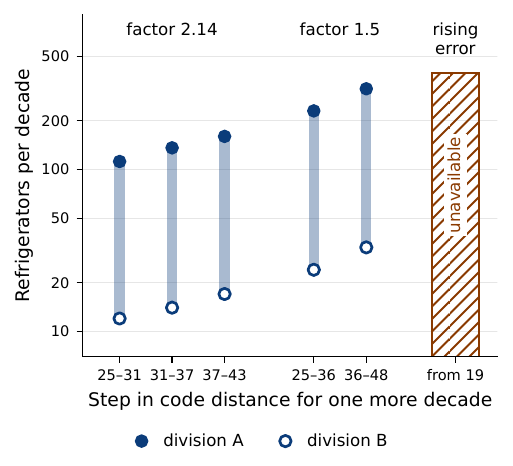}
\caption{Reference refrigerators needed for the decoupling of the qubits that
one more decade of suppressed logical error adds to 1{,}537 logical qubits.
Each bar runs from division B of the attenuation (open circle) to division A
(filled circle), and the label under it gives the step in code distance that
the decade takes. At a constant suppression factor of 2.14 the three decades
from distance 25 take 12 to 112, 14 to 136 and 17 to 160 refrigerators. At a
constant factor of 1.5 the first two take 24 to 230 and 33 to 315. The last
column starts from distance 19 and supposes that the physical error keeps
rising by 2.5 to 4\% per ring of added qubits, a ring being a step of two in
distance, which is the size effect of Section~\ref{sec:size} extrapolated at
its average over the chip. A further decade is then unavailable.}
\label{fig:decade}
\end{figure}

Figure~\ref{fig:decade} gives the power per decade, counted in refrigerators, for the decoupling of 1{,}537 logical qubits. It takes each logical qubit as a full patch of distance 25, with 1{,}249 qubits, about twice the 584 per logical qubit of the design in Ref.~\cite{gidney2025}, so its counts are about twice those of Table~\ref{tab:dd}. At a constant suppression factor of 2.14 a decade takes about six units of distance. From distance 25 that adds 679 qubits to each logical qubit, and their decoupling takes 12 to 112 more refrigerators. Each further decade adds more qubits than the last, because a patch of distance $d$ has about $2d^{2}$ qubits: the second decade takes 14 to 136 refrigerators and the third 17 to 160. This slow rise is the overhead that the threshold theorem allows, and it holds only for a constant suppression factor. Section~\ref{sec:size} shows that the physical error rises with the size of the code, and Section~\ref{sec:discussion} gives the consequence for the power per decade.

\paragraph*{One resource among five.} Decoupling is one of five resources that the threshold theorem uses and does not count, as listed in Ref.~\cite{hagarWatt}. The others are the calibration of a drifting device, decoding within the cycle, the finite coherence time, and the entropy removed through measurement and reset. The records give information on three of them. Calibration must track the drift of Appendix~\ref{sec:drift}, which is about 10\% and stays correlated for tens of minutes. Decoding needs the syndromes outside the refrigerator: sending them raw from the 4~K stage takes about 0.92~$\mu$W for each syndrome bit in each round \cite{hagarWatt}, or 0.57~mW for the 624 bits of a distance-25 patch, compared with the 2.7~mW left at that stage by the decoupling of the same patch. Reset and readout act on every measure qubit in every cycle of the published circuits, and the heat of neither is in my estimate. The figures of this section are a lower bound on the cooling power needed for one logical qubit.

\paragraph*{Links between refrigerators.} A machine divided among refrigerators needs quantum links between them. A surface code can be joined across such a link along a seam, a line of qubits whose gates cross the link, and it tolerates a seam that is noisier than the rest of the code. Simulations place the threshold for the error at the seam near 10\% when the error elsewhere is near 1\%, and find little loss when the seam is ten to fourteen times noisier than the rest \cite{ramette2024}. 

Measurements exist for links between chips. Inside a single cryostat, the most recent gives a cross-chip gate fidelity of 94.75\%, an error about fifteen times that of a local gate \cite{ibmLink2026,hagarIBM}, and an earlier one gives a remote CNOT gate with a fidelity of 93.3\% \cite{heya2025}. An error of that size is below the threshold for a seam, and it is larger than the seam errors that the simulations find nearly harmless. Between two refrigerators, a cold waveguide has carried qubit states over 5~m with a transfer fidelity of 85.8\% and a Bell state of 79.5\% \cite{magnard2020}, and over 30~m with a Bell state of 80.4\% \cite{storz2023}. An error of that size is above the threshold for a seam. No report exists of a two-qubit gate between error-corrected patches in separate refrigerators. At the 584 physical qubits per logical qubit of that machine, each reference refrigerator holds 16 to 150 of its logical qubits. A logical qubit then shares its refrigerator with at most about 150 of the other 1{,}536, and an operation with any of the rest must cross a link. 

The cooling limit thus adds noise to every operation between refrigerators, and that noise belongs in the resource estimate together with the heat. The limit applies to a design that runs active error correction on transmons, drives them through dissipative attenuators as in Ref.~\cite{krinner2019}, and decouples the idle qubits: the design must add links, which add noise, or redesign its cold electronics, which adds time and new problems. In contrast, current estimates for factoring count neither the refrigerators nor the links: they assume a single connected array of qubits \cite{gidney2025}.

\paragraph*{Other remedies.} The alternatives to dividing the machine are to lower the heat of each pulse, with less attenuation or with control electronics inside the cryostat, or to build refrigerators with more cooling power. Appendix~\ref{sec:remedies} reviews them, together with the published thermal limits of the refrigerator. Each of these routes would take years to develop, and each brings noise sources of its own into the cold stages. 

\section{An error rate that rises with the size of the code}\label{sec:size}

\begin{figure*}[t]
\includegraphics[width=\textwidth]{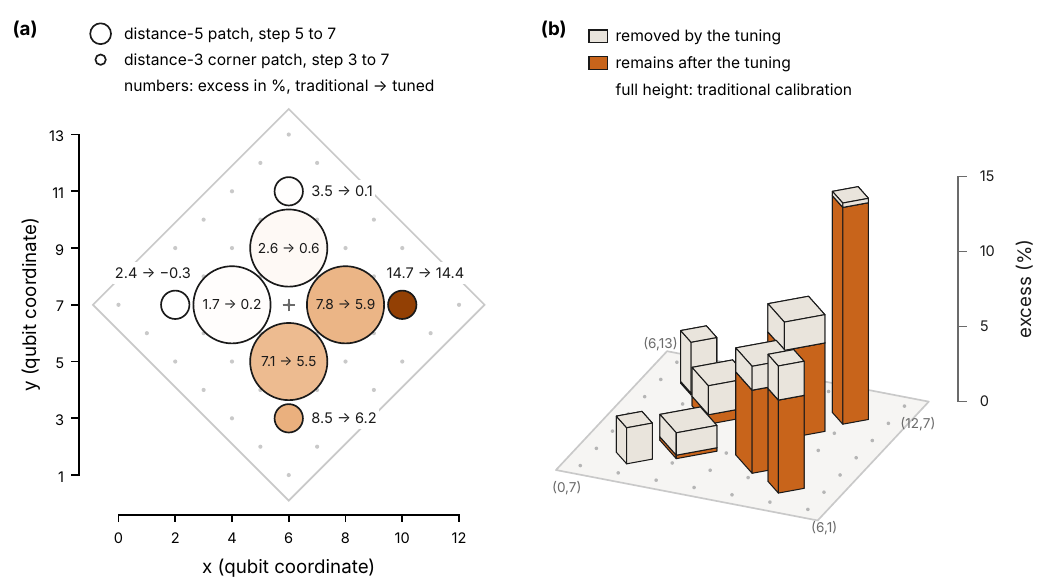}
\caption{The excess of the firing rate toward distance 7 in the reinforcement-learning data, by patch. (a) Plan of the chip. Each circle stands at the center of a patch, in the qubit coordinates of the circuit files: large circles are the four distance-5 patches, with the step from distance 5 to 7, and small circles the four distance-3 corner patches, with the step from distance 3 to 7. The numbers give the excess in percent under the traditional calibration and after the tuning by reinforcement learning, and the shade follows the second. The dots are the data qubits of the distance-7 patch. (b) The same eight values as columns on the plane of the chip: the plan of (a) tilted back, with $x$ to the right and $y$ away from the viewer, and turned by 22 degrees so that no column hides another. The full height of a column is the excess under the traditional calibration, and the dark part is what remains after the tuning. The columns stand at the patch centers only, and the data do not give the shape between them.}
\label{fig:patches}
\end{figure*}

The detection probability rises with the size of the code. Google reports the trend in its memory experiments, attributes it to finite-size effects and to parasitic couplings between qubits, and expects both to saturate at larger processor sizes \cite{google2025below}. The two causes for this rise are separable. Most of it is the finite-size effect: a stabilizer, or check, at the edge of a small patch touches fewer qubits and takes part in fewer gates than the same stabilizer inside a larger patch. To remove this finite-size effect I compare each stabilizer of a small patch with the same physical stabilizer inside a larger patch, and I keep a stabilizer only when its circuit, and the circuit of every qubit within two couplings of it, is identical in the two patches, operation by operation and moment by moment. For such a stabilizer the standard noise model predicts a ratio of firing rates of exactly one, and a simulation of Google's noise model on the published circuits confirms it. All three archives, which Appendix~\ref{sec:data} describes together with the names used here for their data, supply such comparisons: the stability archive at five patch sizes, and the other two at distances 3, 5 and 7. Table~\ref{tab:size} gives the excess of the firing rate in the larger patch. For each stabilizer I take the ratio of the two rates in every file, a file being one basis and one run length, and then the median over the files. Appendix~\ref{sec:sizedata} gives the figures behind every statement of this section.

\begin{table}[t]
\centering
\setlength{\tabcolsep}{3pt}\small
\begin{tabular}{llccl}
\toprule
Data & Step & Stab. & Excess & By pair of patches\\
\midrule
2026 & 4 to 5 & 12 & $2.3\pm0.8\%$ & 1.0, 3.6\\
2026 & 3 to 5 & 14 & $3.2\pm1.0\%$ & 0.3 to 10.2 (7 pairs)\\
2026 & 6 to 7 & 20 & $4.1\pm0.5\%$ & one pair\\
2026 & 4 to 7 & 3 & $8.1\pm3.0\%$ & 5.3, 13.5\\
2024 & 3 to 5 & 24 & $1.5\pm0.4\%$ & $-1.4$ to 4.7 (12 pairs)\\
2024 & 5 to 7 & 24 & $3.3\pm0.6\%$ & 0.8, 5.8\\
2024 & 3 to 7 & 4 & $5.9\pm3.5\%$ & $-0.2$, 12.0\\
RL & 3 to 5 & 32 & $2.6\pm0.5\%$ & $-0.5$ to 7.8 (16 pairs)\\
RL & 5 to 7 & 48 & $4.8\pm0.5\%$ & 1.7 to 7.8 (4 pairs)\\
RL & 3 to 7 & 8 & $7.3\pm1.9\%$ & 2.4 to 14.7 (4 pairs)\\
\bottomrule
\end{tabular}
\caption{Excess of the firing rate of a stabilizer in the larger patch over the same stabilizer in the smaller patch, for stabilizers whose circuit and that of every qubit within two couplings is identical in both. For each stabilizer the excess is the median over the files of the ratio of the two rates. The standard noise model gives zero in every row. Errors are standard errors over stabilizers. The last column gives the mean excess of each pair of patches, in percent; a row that rests on one or two pairs is as uncertain as the spread between them. Each 2026 entry uses two run lengths and both bases, each 2024 and RL entry eight run lengths and both bases. RL denotes the reinforcement-learning data under the traditional calibration.}
\label{tab:size}
\end{table}

\paragraph*{The result.} The same stabilizer, running the same gates on the same qubits, fires more often when the code around it is larger. It does so each time the code is enlarged and in all three sets of runs. The rise is 1.5 to 5\% at each step (Table~\ref{tab:size}). It adds up to about 5\% from distance 3 to distance 7 in the 2024 data, to about 8\% from distance 4 to distance 7 in the 2026 data, and to about 7\% from distance 3 to distance 7 in the reinforcement-learning data. Google's published averages, compared with its own simulation, give the same total. The excess is positive in 180 of 189 comparisons. Patches of different sizes were run at different times, and the variation between runs is too small to account for it. In the reinforcement-learning data one set of control settings serves all the patches, so a difference in calibration between the small patch and the large patch does not produce the excess there.

\paragraph*{Its pattern.} The excess does not depend on the distance to the added qubits. Stabilizers far from the added qubits show the same excess as stabilizers next to them. What I found is that it depends on the position of the stabilizer on the chip: it is two to four times larger on one side of the chip than on the other, the stabilizers with a large excess are the same in every comparison they enter, and the excess is larger on the same side of the chip in all three archives, which were published over two years. This points to a property of the device or of its design. After the tuning by reinforcement learning the excess toward distance 7 remains on that side only (Fig.~\ref{fig:patches} and Appendix~\ref{sec:sizedata}).

\paragraph*{Its nature.} The additional errors are ordinary local errors. The joint failures of adjacent stabilizers, which count the faults on the qubits they share, rise in step with the firing rate. This shows a rise in the errors on data qubits, and misread measurements alone do not explain the excess. The pattern of the detection events assigns the added errors to the gates, and it excludes a longer cycle in the larger patch as their source (Appendix~\ref{sec:sizedata}). The joint failures of distant stabilizers do not change measurably. A larger code raises the error rate of each qubit, and the added errors show no measurable correlation with one another. This is a different failure from the correlated noise at the center of the debate on the feasibility of fault tolerance.

\paragraph*{Its cause.} The cause is unknown. A condition common to the whole chip, such as a higher temperature, does not explain the part of the rise that the tuning leaves on one side (Appendix~\ref{sec:sizedata}). The joint failures of distant checks limit the possible causes further. A shared disturbance that fluctuates from round to round raises the firing rates of all checks together and so adds to their covariance. No such addition is measured, which limits a fluctuating disturbance to about half of the excess (Appendix~\ref{sec:sizedata}). The rest is steady: it raises the error rates by a fixed amount and leaves the errors independent. Candidates are the power in shared control or readout lines and a static coupling of long range. On IBM hardware, in circuits of up to 23 qubits run without decoupling, the effective error rates of syndrome circuits also rise with the size of the circuit: the depolarizing parameter fitted to a four-qubit stabilizer measurement is 0.044, against 0.030 for the two-qubit measurements that compose it, a rise that the authors attribute to crosstalk \cite{gicev2023}.

\paragraph*{Saturation?} Google's expectation that the rise saturates rests on an earlier processor of 68 qubits, where the measured gate error levels off with the number of operating qubits \cite{klimov2024}. That result is a fit: the error against the number of operating qubits is fitted with a saturating exponential whose scale is $22\pm10$ qubits, and the reference states no mechanism that would produce a ceiling. The error rises with the number of operating qubits in unoptimized configurations as well as in optimized ones. Optimization lowers the rise by a factor of about 5.6 and does not remove it, so the more plausible interpretation is that the hardware causes the rise. 

Google's fit also makes a prediction for the codes measured here, which have 17, 49 and 97 qubits at distances 3, 5 and 7. With a scale of 22 qubits the rise is 97\% complete at distance 7, and the step from distance 5 to distance 7 is 0.27 of the step from distance 3 to distance 5. Across the uncertainty of the fit that ratio runs from 0.07 to 0.45. The supplement of that paper calls the model ``heuristic.'' It gives a scale of $84\pm41$ qubits for simulated processors, with which the ratio is 0.94, and states that the experimental value is the more trustworthy. 

The data, however, show the opposite order. In the 2024 runs the two steps are 1.5\% and 3.3\%. In the 2026 runs the step from distance 4 to distance 5 is 2.3\% and the step from distance 6 to distance 7 is 4.1\%, where the fit predicts a ratio of 0.20. In the RL runs the two steps are 2.6\% and 4.8\%. In all three archives the later step is the larger, at the size at which the fit predicts that the rise is nearly complete. Google's published averages for the 2024 data give the earlier step as the larger, within their rounding (Appendix~\ref{sec:sizedata}). The later steps rest on one to four pairs of patches, and the fit is to gate errors on another processor, so a ceiling at a larger size remains possible. Yet the saturation measured on 68 qubits does not appear in these data up to 97 qubits. The pattern of the excess supports the same conclusion. A disturbance that reaches a qubit only from its neighbors stops growing once all its neighbors operate, and it would place the excess on the qubits next to the added ones. The excess measured here is independent of that distance. A cause shared across the patch has no such ceiling, and it stops growing only when the patch exceeds its reach.

\paragraph*{The assumption behind Google's scaling projections.} Google has published two arguments that calibration scales, and both assume that errors have local causes. 

The first projects the gate error to a code of distance 23 on simulated processors \cite{klimov2024}. The simulation predicts errors from a model of four mechanisms in which a gate is disturbed by its nearest and next-nearest neighbors, and it draws the parameters of each simulated qubit independently of the others. A cause that acts across the patch is absent from it by construction, and saturation follows from a model with local causes alone. The authors of that paper expect larger processors to meet error mechanisms that are irrelevant today or undiscovered. 

The second steers the control parameters by reinforcement learning, with the detection rate as its objective \cite{sivak2026}. Its scaling to distance 15 is also a simulation. It rests on the premise that the rate of each detector depends only on the gates inside that detector's region, and it characterizes the floor of the logical error by a single suppression factor at all distances, which is a physical error independent of the size of the code. The size effect measured here is a dependence of a detector's rate on qubits outside its region, with a fixed circuit inside it. Neither projection for calibration scaling contains this effect, so neither addresses it.\footnote{Google's remedy for an error rate that rises is calibration: the optimization of frequencies before a run and the steering of control parameters during it \cite{klimov2024,sivak2026}. Reference~\cite{sivak2026} reports that such steering adds no overhead, under two conditions that its simulations assume and that the data here put in question: a drift slower than the learning, and a physical error independent of the size of the code. The power that calibration draws, as the code grows, is the subject of a later paper.} 

The archive that accompanies the second argument tests the effect directly. Tuning on the distance-7 circuit lowered the firing rates of the distance-7 patch by 5.7\% and those of the distance-5 patches by 3.3 to 4.0\%. The excess from distance 5 to distance 7 fell from $4.8\pm0.5\%$ to $3.1\pm0.5\%$, and the excess from distance 3 to distance 5 stayed at $2.6\pm0.5\%$. The tuning lowered the excess of each of the four distance-5 patches by the same 1.5 to 1.9 points, so the side that started low ended near zero, at 0.2 and 0.6\%, and the other side kept 5.5 and 5.9\% (Fig.~\ref{fig:patches} and Appendix~\ref{sec:sizedata}). The best calibration that Google has published removes about a third of the excess at the size on which it was trained, and none of it at the smaller size. The reference reports no suppression factor for these runs, because tuning at distance 7 alone could bias the factor upward. Its supplement states the condition for scaling: the number of control parameters behind each detector must stay bounded as the system grows, and gate crosstalk violates that condition. The data do not show the end of the rise in the physical error rate. The consequence of such a rise has been worked out for concatenated codes: the accuracy of error correction then has a cap \cite{fellous2021}.

\section{Discussion}\label{sec:discussion}

\paragraph*{The departures and the logical error.} The code works. With the drift, the bursts and the rising error per check all present, the logical error still falls with the size of the code, at the rate reported by Google \cite{google2025below,eickbusch2026}. My reanalysis confirms that rate. From the outputs of Google's matching decoder in the 2024 archive I obtain a logical error of 0.169\% per cycle at distance 7 and a suppression factor of $2.06\pm0.21$ from distance 3 to distance 5 and $2.07\pm0.14$ from distance 5 to distance 7. Google reports 0.171\% and $2.04\pm0.02$ for that decoder. For its neural-network decoder, which I did not rerun, it reports 0.143\% and $2.14\pm0.02$ \cite{google2025below}.

But the logical error cannot show the rise in the physical error rate. With the measured rise, the model of Appendix~\ref{sec:sizedata} predicts a suppression factor about 10\% lower for the second step than for the first. Three uncertainties are each as large as that difference or larger. The spread between patches is $\pm0.21$ and $\pm0.14$ in my reanalysis, and Google's own logical errors give 2.15 and 2.12 for the two steps. The choice of fit moves the factor by 10 to 15\%, and a fit-free reanalysis of the same data finds a deeper advantage from distance 5 to distance 7 than from 3 to 5 \cite{vezvaee2026}. The choice of decoder can move it further.\footnote{In a neutral-atom demonstration below threshold, the ratio of logical errors between distances 3 and 5 is 1.24 with a standard decoder, 1.69 when the decoder uses the record of lost atoms, and 2.14 with a neural network trained on the experiment's own runs \cite{bluvstein2025}.} The two measured steps therefore cannot distinguish a constant factor from a falling one, and the comparison of single checks in Section~\ref{sec:size} is the finer test.

Most importantly,  the outcome at larger code sizes is open. The conditions of the threshold theorems are sufficient, and whether they are also necessary is unknown \cite{preskill2013}. A departure from them removes the guarantee that the logical error keeps falling as the code grows, and it does not imply an end to the fall.

\paragraph*{The two problems make each other worse.} The power per decade in Section~\ref{sec:dd} assumed a constant suppression factor, and the rise measured in Section~\ref{sec:size} contradicts that assumption. The logical error at distance $d$ depends on the physical error raised to the power $(d+1)/2$, and a step of two in distance adds one ring of qubits around the patch. A physical error that rises with each added ring is raised to a power that itself grows with the distance, so the penalty grows with the distance: each added ring gives less suppression and draws the same decoupling heat. If the rise continues beyond distance 7, the logical error stops falling, a further decade of suppression becomes unavailable at any price, and the power per decade grows without bound inside the range of distances used in resource estimates for factoring. Reference~\cite{hagarWatt} already identified this as the sign of noise that departs from the assumptions of the threshold theorem, and proposed to measure it.\footnote{The drift and the bursts have effects that grow with the machine in the same way (Appendix~\ref{sec:driftbursts}).}

\paragraph*{A design rule.} In the spirit of the scaling rules that arose from the study of faults and guided classical hardware, the model of Appendix~\ref{sec:sizedata} gives the size at which the fall stops. If a code suppresses errors by a factor $\Lambda$, measured over a range of distances whose middle is $d_{\Lambda}$, and the error per check rises by a fraction $r$ with each ring, the logical error stops falling near distance
\begin{equation}
d^{*}\approx d_{\Lambda}+\frac{\ln\Lambda}{\ln(1+r)}.
\label{eq:design}
\end{equation}
Beyond $d_{\Lambda}$ each unit of distance divides the suppression factor by $1+r$, and the fall stops when that factor reaches 1. Google's measurement spans distances 3 to 7, so $d_{\Lambda}=5$, and with $\Lambda=2.14$ this is distance 36 for a rise of 2.5\% per ring and distance 24 for a rise of 4\%. A patch of distance $d$ has about $2d^{2}$ qubits, so the limit lies at about 1{,}150 to 2{,}600 physical qubits per logical qubit, and a larger patch buys no further suppression. The distance of the factoring estimate, 25, or about 1{,}250 physical qubits per logical qubit, lies inside this range \cite{gidney2025}. The two rates are averages over the chip. The rise is larger on one side of the chip, and a code that extends over both sides is limited by the side with the larger rise. The rule should therefore be applied to each region with its own rate: for the side that keeps 5.5 and 5.9\% after the tuning, the limit is distance 18 to 19 (Appendix~\ref{sec:sizedata}).

\paragraph*{Assumptions of the rule.} The rule holds for any platform that runs a surface code. The values of $\Lambda$ and $r$ used here are those of Willow, and the test of Section~\ref{sec:size} measures $r$ on any other platform. The numbers it gives are orders of magnitude, for three reasons.

First, the uncertainty of 10 to 15\% in $\Lambda$ moves the limit by about four to seven units of distance.

\begin{figure}[t]
\includegraphics[width=\columnwidth]{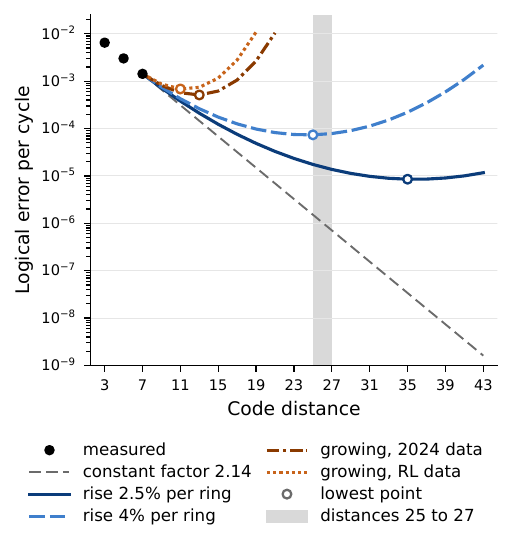}
\caption{Projected logical error per cycle against code distance. The three
measured points and a constant suppression factor of 2.14 give the dashed line.
The four curves follow the model of Appendix~\ref{sec:sizedata}, each calibrated
to the same factor of 2.14 over distances 3 to 7 and anchored at 0.143\% at
distance 7. With a constant rise of 2.5\% or 4\% per ring the error is lowest
at distance 35 or 25, a gain of 167 or 19 over distance 7. With a rise that
keeps growing as in the 2024 or the RL data it is lowest at distance 13 or 11,
a gain of 2.8 or 2.1. From distance 7 to 9 the four cases give factors of 1.99,
1.90, 1.75 and 1.64, and from 9 to 11 factors of 1.89, 1.76, 1.43 and 1.27.
The rates of 2.5 and 4\% are averages over the chip. The band marks distances 25 to 27.}
\label{fig:growth}
\end{figure}

Second, the rule takes the rise per ring as constant. In all three archives the second ring raised the error more than the first, and a rise that grows in this way would stop the fall sooner, so that Eq.~(\ref{eq:design}) would give an upper limit. The data are too few to settle the point: three archives, codes up to distance 7, and later steps that rest on one to four pairs of patches, while Google's own averages give the opposite order (Appendix~\ref{sec:sizedata}). Figure~\ref{fig:growth} gives the limit for each case. If the rise per ring keeps growing at the pace of the two measured steps, the fall stops between distance 11 and 13, and a suppression factor of 1.6 to 1.75 from distance 7 to distance 9 would show it. More data are needed to tell the cases apart. 

Third, the suppression factor in the rule is itself a product of decoupling. On IBM processors Ref.~\cite{vezvaee2026} finds decoupling essential for performance below threshold: without it, a larger code can appear to suppress errors better than a smaller one, and the appearance vanishes once both are decoupled, because decoupling helps the smaller code more. The rule holds only for the decoupling under which $\Lambda$ was measured, and the heat of that decoupling comes with every step in distance. The rule concerns one patch, which at these distances fits in one refrigerator. Operations between patches in different refrigerators cross links that add noise of their own (Section~\ref{sec:dd}), so for a machine divided among refrigerators the rule is optimistic.

\paragraph*{Uses of the rule.} The rule names the two ways to move the limit beyond the distances of the resource estimates: a smaller rise, or a larger margin below threshold. Halving the rise moves the limit about twice as far beyond $d_{\Lambda}$, and a factor of 4 with a rise of 3\% per ring moves it to about distance 52. Finding the cause of the rise matters to a design as much as a better gate does. A continuing rise lowers a suppression factor measured at larger distances by a factor $1+r$ for each unit of distance. A floor on the logical error is a limit on the length of a reliable computation: at the lowest values of Appendix~\ref{sec:sizedata}, about $10^{4}$ to $10^{5}$ logical cycles per logical qubit. Even at one operation per cycle this is 10 to 70 times short of the million operations of a megaquop machine, the milestone proposed for the coming years \cite{preskill2025}.

Here is another way to put this. In 2010 I argued that the claim of quantum computation of arbitrary length below threshold needs reconsideration, because it rests on assumptions about the noise that call for scrutiny, and that a quantum computer with a limit on its scale can still be useful \cite[pp.~25 and 40--41]{hagar2010}. If the rise continues, the data allow fault tolerance of finite length only, and Eq.~(\ref{eq:design}) gives its limit from two measured numbers, the suppression factor and the rise per ring. 

What the data also suggest is a general methodology. Whether a region of the chip shows the rise in physical error rate depends on the calibration and on the size of the code. Under traditional calibration there is no good side and every region rises. The tuning by reinforcement learning then removes the rise on one side of the chip only. At the step from distance 3 to 5 one corner rose by 0.7\%, and by 5.5\% at the step from 5 to 7, which means that at the first step it would have passed as benign (Appendix~\ref{sec:sizedata}).

So a region cannot be certified once. The test has to be repeated at every enlargement, under the actual calibration the machine will run with.

With these qualifications in place, the rule can be applied as follows:
\begin{itemize}
\item Measure the rise by region at the current size, under the working calibration.
\item Compute each region's floor.
\item Compare the worst floor among the regions in use with the logical error that the problem needs.
\item If it falls short, remove the cause or exclude the region and pay in qubits and cooling.
\item Repeat at each enlargement.
\end{itemize}

Either way, there is no free lunch. One pays with additional hardware, time and power consumption, or accepts problems that fit a computation of bounded length, with the bound set by the noise.

\paragraph*{Limits.} Several limits constrain the results here presented. Google's data archives contain no run without decoupling, so the effect of decoupling on the correlations is inferred, with no measurement to support it. The archives also contain no time stamps, so times across shots are lower bounds. Google's papers do not say whether the three sets of 105-qubit runs come from one chip or from several. By the error rates of their single stabilizers, the 2026 and the reinforcement-learning runs share one state of the hardware, and the 2024 runs come from another chip or from the same chip in an unrelated state (Appendix~\ref{sec:sizedata}), so a cause of the size effect that is specific to one device cannot be excluded. A rise with the size of the circuit also appears on IBM hardware, by a different measure \cite{gicev2023}. The size effect is measured from distance 3 to distance 7 in three sets of runs, with patches of different sizes run at different times. Two of its ten comparisons use only three or four stabilizers, five rest on one or two pairs of patches, and the control at a fixed patch size is unavailable. The effect of the tuning by reinforcement learning rests on one tuning run, and the assignment of the added errors to the gates on one archive. The detection events are insensitive to weak shared dephasing (Appendix~\ref{sec:space}). The cooling estimate is for transmons only. It takes its pulse counts from the published circuits, its pulse energy from the design values of Ref.~\cite{krinner2019}, its cooling powers from two refrigerators, and two divisions of the attenuation in place of the true wiring of these processors, known only to Google. Every figure in it is proportional to the pulse energy. The circuit files are models, and the hardware may apply more pulses during measurement than the single echo in the files. The estimate leaves out the heat of flux, readout and reset pulses. Every statement about the size effect beyond distance 7 extrapolates the measured steps. I recorded the traces of only three of the six largest events in the $X$ basis.

\paragraph*{Measurements that would locate the causes.} Seven measurements would settle the open points at the sizes available today, and the group that has the hardware can make all of them. The same runs with decoupling reduced or switched off would show how much of the good behavior depends on it. Google's own figures for the attenuation and the pulse energy, or a measurement of the heat load at the cold stages with decoupling on and off, would replace my estimate of its heat. A small code run alone and then with the rest of the chip operating would separate the size of the code from the number of operating qubits. The same runs with time stamps would give the spectrum of the drift. One stabilizer measured in two patches of equal size would give the variation between patches at a fixed size, which is the one control that the archives lack. The test of identical circuits repeated on a second chip of the same design would separate a defect of one device from a property of the design. A test on an entangled state of many qubits, held for a varying time, would look for the weak shared dephasing invisible to detection events. An eighth measurement needs a larger processor: a stability or memory run on patches of distance 9 and 11, which take 161 and 241 qubits, would show the growth of the size effect with the code.

\section{Conclusion}

With dynamical decoupling running, the code works at the tested sizes, and the logical error falls at the rate reported by Google. Whether that continues depends on two quantities absent from every resource estimate for transmons that I have found: the cooling power drawn by decoupling, and the rise of the error per check with the size of the code. Both can be measured on hardware that exists today. Each of the two quantities points to an engineering task: counting the heat of control in the design of the cold stages, and finding the cause that raises the error of a check as the code grows. Table~\ref{tab:dd} sets the scale of the first task, and Eq.~(\ref{eq:design}) sets the target for the second. The power drawn by the refrigerator per decade of suppressed logical error, at increasing code size, is the measure that shows whether a design has done both \cite{hagarWatt}, and every demonstration of fault tolerance should report it.

\section*{Data and code}
The analysis uses only the public archives of Refs.~\cite{zenodoBelow,zenodoStability,zenodoRL}. The scripts, the record of the analysis as executed, and the intermediate tables are available at \url{https://quantumaudits.tech/audits.html}.

\section*{Competing interests}
The author runs Quantum Audits, an independent consultancy that reviews quantum computing roadmaps. He has written since 2010 on passive error protection, the alternative to the active error correction examined here \cite{hagar2010}. No company funded, commissioned or reviewed this work.

\section*{Use of AI tools}
The conceptualization, the arguments and the analysis in this paper are mine: I chose every test, set its method and interpreted its result. Claude Opus 5.5 and Claude Fable 5.2 (Anthropic) wrote and ran the code, and helped draft the text. I substantially edited it, checked every number and reference against its source, and had each result verified by an independent rerun. I am responsible for all claims.

\clearpage
\appendix
\onecolumngrid

\section{Data and method}\label{sec:data}

\paragraph*{The data.} The below-threshold archive \cite{zenodoBelow} contains, among other sets, surface-code memory runs at distances 3, 5 and 7 on a 105-qubit processor, which I use in Section~\ref{sec:size}, and a distance-29 repetition code on a 72-qubit processor: 100 samples in each of the $X$ and $Z$ bases, acquired in sequence, each with $10^{5}$ shots of 1{,}000 rounds. I analyzed both bases, $10^{7}$ shots and $10^{10}$ cycles each. The tables give the $X$ basis, and Appendix~\ref{sec:zbasis} compares the $Z$ basis with it. The stability archive \cite{zenodoStability} contains 28 stability runs on a 105-qubit Willow processor, on patches of distance 3 to 7, each with 200 rounds and $2\times10^{6}$ shots, together with 720 memory runs on patches of distance 3 to 7 with 2 to 240 rounds. The reinforcement-learning archive \cite{zenodoRL} contains surface-code memory runs on nine patches of distance 3, four of distance 5 and one of distance 7, all inside one distance-7 grid of a Willow processor. Each patch was run in both bases at eight lengths from 10 to 150 cycles, with $10^{5}$ shots per run, once under Google's traditional calibration and once after the controls were tuned by reinforcement learning on the distance-7 circuit. In each case Google applied one set of control settings to all the patches \cite{sivak2026}. Each run comes with its circuit, its detection events, and a reference noise model (SI1000 \cite{gidney2021honeycomb}). SI1000 is the standard circuit-level model in the industry. Every fault in it is independent of every other, so it satisfies the assumptions of the threshold theorems by construction: it has no correlation beyond the qubits of one gate and the two rounds touched by one fault \cite{aharonov2006,preskill2013}. 

The archives contain no time stamps. Google describes both the 72-qubit and the 105-qubit processor as Willow processors \cite{google2025below}. Its papers do not say whether the 105-qubit runs of the three archives come from the same chip. I call the 105-qubit runs of the below-threshold archive the 2024 data and those of the stability archive the 2026 data, after the publication years of the archives, and I call the runs of the third archive the reinforcement-learning data.

\paragraph*{Detection events.} In each round every stabilizer is measured once. A detection event is a change in the outcome of one stabilizer between consecutive rounds; it signals that an error occurred near that stabilizer in that round. I call the pair (stabilizer, round) a detector. In the standard noise model each fault flips at most a few neighboring detectors within two consecutive rounds, so detectors that share no qubit, or that are more than one round apart, fire independently.

\paragraph*{Statistics.} For two detectors $a$ and $b$ I use the covariance $C_{ab}=\langle x_a x_b\rangle-\langle x_a\rangle\langle x_b\rangle$ of their firing indicators over shots, with the mean taken separately for every round so that the slow rise of the firing rate at the start of a shot makes no contribution. For one detector at two rounds separated by a lag $\ell$ I report the correlation coefficient $\rho(\ell)$. An error episode on a data qubit is a run of rounds in which the two stabilizers next to that qubit fire far more often than their mean; on the repetition code the rule is at least 9 firings of the two in 16 rounds. To judge whether an observed number exceeds chance I compare it with a memoryless simulation of the same circuit, run with Stim \cite{gidney2021stim}, in which the SI1000 error rates are scaled so that the mean firing rate matches the data. For the repetition code I use a second, stricter null built from the data. The rounds of each shot are cut into blocks of eight, and the blocks are shuffled among shots. This keeps the rate of every detector and every correlation within eight rounds, and removes all correlation over longer times. I exclude the first and last rounds of every shot.

\paragraph*{Access.} Two of the archives are 43 and 65 gigabytes. I read them remotely by byte ranges, taking only the detection events and the circuits. The reinforcement-learning archive is 7.8 gigabytes, and I read it whole. The scripts are public (see Data and code).

\section{Correlations in space}\label{sec:space}

This appendix and the next report the correlations that remain under decoupling. Each marks its results as confirmations of earlier reports or as new.

\subsection{Detectors that share no qubit fire together}

On the distance-7 stability patch I took the 750 pairs of stabilizers that lie at least six lattice steps apart. In the circuit model no single fault touches both members of such a pair. Their covariance in the same round, averaged over the pairs, is $(19.0\pm0.13)\times10^{-6}$, about 140 standard errors from zero. Arms \emph{et al.} found correlations of this kind first, in the distance-7 memory data of the same processor: dozens of significant pairs of detectors at separations that span the chip, which their analysis attributes to correlated measurement errors on pairs of measure qubits and not to chains of errors on data qubits \cite{arms2025}. The stability data confirm the finding. Table~\ref{tab:space} adds the dependence of this excess covariance on the separation of the two stabilizers and on the number of rounds between the two detection events.

\begin{table}[htb]
\centering
\begin{tabular}{lc@{\hspace{0.6cm}}lc}
\toprule
Separation & $C$ $(10^{-6})$ & Lag (rounds) & $C$ $(10^{-6})$\\
\midrule
4.2--5.2 & 39 & 0 & 19.0\\
5.2--6.2 & 22 & 1 & 13.9\\
6.2--8.2 & 8 & 2 & 5.1\\
8.2--9.5 & 3.5 & 3 & 2.3\\
9.5--11 & 1.9 & 5 & 1.1\\
11--13 & $-0.6$ & 10 & 1.0\\
 & & 20 & 0.2\\
 & & 100 & $-0.1$\\
\bottomrule
\end{tabular}
\caption{Covariance between detectors that share no qubit, distance-7 stability run on the 105-qubit processor, $2\times10^{6}$ shots. Left: same round, by Euclidean separation in lattice units. Right: pairs at least six lattice steps apart, by lag.}
\label{tab:space}
\end{table}

The excess covariance falls steeply with separation, by a factor of 20 between 4.6 and 10.2 lattice units, and it disappears within three rounds. A power law with exponent near $-4$ and an exponential with a length of 1.3 lattice units describe the fall about equally well, and neither is a good fit. The threshold theorems tolerate correlations that fall fast enough with distance: on a two-dimensional array the weight of correlated pairs must fall faster than the inverse square of their separation \cite{aharonov2006,preskill2013}. The measured fall meets this condition. Summed over an unbounded patch, the pairs beyond four lattice units would add 2 to 3\% to the variance of a detector. The excess covariance is a correction permitted by the theorems and absent from the reference model. A decoder built on that model is slightly mismatched. 

Removing the 1{,}050 shots with the largest total number of events changes the mean covariance from 19.0 to 18.7, so rare bursts do not produce it. The covariance of neighboring pairs is the same on all five patch sizes. The effect is a property of the chip under operation: some process couples the errors of qubits several sites apart within a few rounds, and decoupling does not remove it. A correlated measurement error fires both detectors in two consecutive rounds, and the covariance at a lag of one round, 13.9, is indeed close to the one at lag zero, 19.0. The explanation of Ref.~\cite{arms2025}, a correlated measurement error, predicts this. 

The repetition code supplies a control. The data qubits of that code are in a product state, and its detectors show an excess of the same kind: 12, 7 and $1.2\times10^{-6}$ at separations of 4.2--5.2, 5.2--6.2 and 6.2--8.2 lattice units, for detectors that share no qubit and are not neighbors along the chain. The excess covariance depends on the separation of the two detectors on the chip, and it is independent of their separation along the chain of the code. It needs no entanglement between the qubits involved, and its dependence on position is that of a coupling between measure qubits that are physically close, in readout or in gates.

\subsection{A bound on strong shared disturbance, and none on weak shared dephasing}

At the largest separations on the patch the covariance is at most about $2\times10^{-6}$. A disturbance that affected every qubit of the patch at once would add the same covariance to every pair, whatever the separation. A common fluctuation of the firing rate of relative size $\sigma$ adds $p^{2}\sigma^{2}$ to the covariance of every pair, with $p=0.073$ the mean firing rate. Such a common part is therefore at most about 1.9\% of a detector's error probability. Expressed as a length, a common part of this size would outweigh the independent errors only on a line of more than about 50 detectors.

This bound covers strong disturbances only. A detection event responds to the square of an accumulated phase error, so a weak dephasing of strength $\sigma$ per round that is shared by all qubits enters the covariance only at order $\sigma^{4}$. Detection events are sensitive to strong, local, short-lived correlations, and a weak, global dephasing needs a test of another kind, such as the decay of an entangled state of many qubits.

\section{Correlations in time}\label{sec:time}

\subsection{Strong episodes have the lifetime of leakage}

Reference~\cite{eickbusch2026} reports that leakage to the third level of the transmon persists for 10 to 15 rounds and produces time-correlated detection events. My count of error episodes agrees with this. Table~\ref{tab:episodes} compares the number of episodes of a given length with the null: the memoryless simulation for the 105-qubit processor, and the shuffled data for the repetition code.

\begin{table}[htb]
\centering
\begin{tabular}{lccc@{\hspace{1cm}}lccc}
\toprule
\multicolumn{4}{c}{105 qubits, distance 7, 200 rounds} & \multicolumn{4}{c}{72 qubits, repetition code, 1{,}000 rounds}\\
Length & Data & Model & Ratio & Length & Data & Shuffled & Ratio\\
\midrule
8--11 & $9.1\times10^{-2}$ & $4.1\times10^{-2}$ & 2 & 16--23 & 0.43 & 0.24 & 1.8\\
12--16 & $7.5\times10^{-3}$ & $1.4\times10^{-3}$ & 5 & 24--31 & 0.15 & $1.5\times10^{-3}$ & 100\\
17--24 & $5.6\times10^{-4}$ & $2.3\times10^{-5}$ & 25 & 32--47 & 0.095 & $1.3\times10^{-4}$ & 700\\
25--36 & $2.9\times10^{-5}$ & $1\times10^{-7}$ & 290 & 48--63 & 0.022 & $2.5\times10^{-7}$ & 89{,}000\\
37--54 & $2.0\times10^{-6}$ & 0 & & 64--127 & 0.0091 & 0 & \\
55--80 & $8\times10^{-8}$ & 0 & & 128--255 & 0.00015 & 0 & \\
$>80$ & 0 & 0 & & $>255$ & $2\times10^{-7}$ & 0 & \\
\bottomrule
\end{tabular}
\caption{Error episodes by length in rounds. 105-qubit processor: per data qubit per shot. Repetition code: per shot, summed over the chain, $10^{7}$ shots, against $4\times10^{6}$ shuffled shots. The two detection rules and the two nulls differ, so each half is to be compared with its own null and not with the other half.}
\label{tab:episodes}
\end{table}

On the repetition code the excess over the shuffled data begins near 20 rounds and grows steeply with length. Arms \emph{et al.} describe these episodes in the same archive, as pairs of neighboring detectors that flip for many consecutive rounds, about once per 28~ms, with a duration that peaks at 16 rounds and has a long tail \cite{arms2025}. The longest episode by my rule lasts 272 rounds in the $X$ basis and 440 rounds in the $Z$ basis, less than half a millisecond. Google reports a rarer and longer kind, about one per hour, in which a single detector stays high for 1 to 2~ms \cite{google2025below}; there are too few of these to appear in Table~\ref{tab:episodes}. The 200-round stability runs alone cannot show the longest episodes, because a run of 200 rounds is no longer than its own longest episodes. The episodes are unevenly spread among the qubits. Baral and Khatri find that four qubits cause 78\% of the single-qubit faults on the 105-qubit processor \cite{baral2026}. On the repetition code five of the 27 data qubits that lie between two checks account for 40\% of the episodes longer than 32 rounds. They are the same five qubits in both bases, and the rate of long episodes per qubit is the same in the two bases to within 1\%, so the episodes are a property of particular qubits and not of the state of the code.

\subsection{The decay shows a spread of lifetimes}

A single lifetime predicts an exponential decay of $\rho(\ell)$. On the 105-qubit processor the same-detector correlation is 43.5, 23.1, 13.5, 6.9, 2.9 and 1.26 $(\times10^{-4})$ at lags 2, 3, 5, 10, 20 and 50. Over lags 3 to 50 a power law with exponent near $-1.1$ fits with $\chi^{2}=3$ on 46 points, against $\chi^{2}=43$ for one exponential. A spread of lifetimes produces a power law. On the repetition code the correlation over lags 3 to 300 follows neither one exponential nor a power law; two lifetimes, 6.5 and 18 rounds, above a constant floor fit ten times better than one lifetime of 12 rounds. On both processors the data agree with leakage as the cause, with a distribution of lifetimes in place of a single one.

\subsection{The error rate drifts, with a memory from a fraction of a millisecond to tens of minutes}\label{sec:drift}

Arms \emph{et al.} reported the slowest part of the drift first: the total noise of the repetition-code run falls by about 7\% over the first three-fifths of the samples and recovers, over at least six hours \cite{arms2025}. The correlation function shows the variation of the error rate on the time scales between one round and those hours. Beyond a lag of about 100 rounds $\rho(\ell)$ stops falling and stays at a constant level. Table~\ref{tab:drift} follows it within a shot and then across shots, where the correlation between the counts of one detector in two shots is expressed per pair of rounds so that the two halves of the table use one scale.

\begin{table}[htb]
\centering
\setlength{\tabcolsep}{3pt}\small
\begin{tabular}{lcc@{\hspace{0.3cm}}lcc}
\toprule
Rounds & 105 q. & 72 q. & Shots & 105 q. & 72 q.\\
\midrule
2 & 43.5 & 111 & 1 & 0.42 & 7.2\\
10 & 6.9 & 51 & 10 & 0.38 & 5.4\\
50 & 1.26 & 10.4 & 100 & 0.35 & 4.8\\
100 & 0.96 & 7.9 & 1{,}000 & 0.29 & 3.4\\
500 & & 7.3 & $10^{4}$ & 0.17 & 2.6\\
900 & & 6.5 & $10^{5}$ & & 2.1\\
 & & & $10^{6}$ & & 1.4\\
\bottomrule
\end{tabular}
\caption{Same-detector correlation $(\times10^{-4})$ by lag, in rounds within a shot (left) and in shots (right), on the 105-qubit and on the 72-qubit processor. The memoryless model gives zero beyond lag 1.}
\label{tab:drift}
\end{table}

On the 72-qubit processor this constant level of about $7\times10^{-4}$ continues past the end of the shot: the next shot is correlated at $7.2\times10^{-4}$, and the correlation is still $1.4\times10^{-4}$ after $10^{6}$ shots. It vanishes by $3\times10^{6}$ shots, which is the scale of the run itself, so the data cannot tell a very slow fluctuation from a trend. A shot of 1{,}000 rounds lasts about a millisecond, so $10^{6}$ shots take at least 17 minutes; the $X$ and $Z$ samples were probably taken alternately \cite{arms2025}, which doubles that bound. A correlation of that size means that the firing rate of each detector varies slowly by about 10\% of its mean over the run, and by 8\% within one sample of $10^{5}$ shots. The mean rate of the whole chain moves from 0.0513 at the start of the run to 0.0477 and back to 0.0496, the 7\% fall and recovery reported in Ref.~\cite{arms2025}. On the 105-qubit processor the slow variation is about 2\% and lasts for at least $10^{4}$ shots. Slow fluctuation of qubit coherence, as produced by two-level defects, would look like this, and so would slow drift of control parameters. The time scale agrees with the fluctuations of relaxation times that Google traced to individual defects, which change on a scale of 15 minutes \cite{klimov2018}. The data do not separate the two sources for a single detector.

Part of this slow variation is common to all detectors. On the repetition code two different detectors keep a covariance of about $1.4\times10^{-6}$ at lags of 200 to 800 rounds, against $37\times10^{-6}$ for one detector with itself, and a covariance of 0.4 to 1.3 $\times10^{-6}$ persists across shots out to $10^{6}$ shots. About 4\% of the slow variance is common to all 28 detectors, which moves the firing rate of the whole chain together by 2.0 to 2.4\%. Defects in different qubits fluctuate independently. They can account for the drift of each detector, and they leave the common part to a source that the qubits share, such as the control electronics, whose temperature fluctuations Ref.~\cite{sivak2026} names as a source of drift. Whether this common part extends beyond the 29 qubits of this code is unknown.

A decoder is calibrated once, and it then assumes fixed error rates. When the true error rates move by several percent on time scales longer than a shot, the decoder works with wrong rates. When the rates of all qubits move together, the mismatch is correlated across the code. Whether this drift is visible in the logical error is an open and answerable point, since the archives include the decoder's predictions.

\subsection{Bursts: a confirmation}\label{sec:bursts}

Google reports that rare bursts limit this code: six large bursts in $2\times10^{10}$ cycles, about one per hour, each raising the detection probability on a neighborhood of roughly 30 qubits and decaying with a time constant of about 400~$\mu$s \cite{google2025below}. Arms \emph{et al.} count 23 events with a looser criterion \cite{arms2025}, and Baral and Khatri locate the six and find that they spread in the plane of the chip and not along the code \cite{baral2026}.

My own search agrees with these counts. For every shot I took the largest number of detection events on the whole chain in any window of 64 rounds. The mean of a window is 90, and no shuffled shot exceeds 182. In the $X$ basis 75{,}083 of the $10^{7}$ shots reach 180, where the shuffled data predict about 8, and nearly all of these are leakage on two qubits at the same time: the excess is on about four detectors. Eight shots in the two bases exceed 300 events. Of the five whose traces I recorded, four are bursts: 17 to 21 of the 28 detectors fire at more than twice their mean rate, for 166 to 460 rounds, on a connected stretch of about half the chain. In the $Z$ basis two further shots, with 277 and 293 events, show the same profile, with 15 and 16 detectors raised. The two runs contain between four and nine bursts, in agreement with Google's six. A shot of 1{,}000 rounds is too short to follow a burst to its end.

\subsection{The $Z$ basis replicates the $X$ basis}\label{sec:zbasis}

The $Z$-basis run is an independent set of $10^{7}$ shots on the same chain. Table~\ref{tab:xz} compares its numbers with those of the $X$ basis. Every result of this section holds in both.

\begin{table}[htb]
\centering
\setlength{\tabcolsep}{4pt}\small
\begin{tabular}{lcc}
\toprule
Quantity & $X$ & $Z$\\
\midrule
Mean firing rate & 0.0494 & 0.0475\\
Episodes of 24--31 rounds, data/null & 100 & 120\\
Episodes of 32--47 rounds, data/null & 700 & 760\\
Lifetimes (rounds) & 6.5, 18 & 6.9, 20\\
Longest episode (rounds) & 272 & 440\\
$\rho$ at 500 rounds $(10^{-4})$ & 7.3 & 8.7\\
$\rho$ across $10^{6}$ shots $(10^{-4})$ & 1.4 & 1.5\\
Slow variation of a detector's rate & 10\% & 11\%\\
Shared part of slow variance & 4\% & 2\%\\
Common movement of the chain & 2.4\% & 2.1\%\\
Bursts & 2--5 & 2--4\\
\bottomrule
\end{tabular}
\caption{The repetition code in the two bases, $10^{7}$ shots each.}
\label{tab:xz}
\end{table}

\section{Drift, bursts and calibration}\label{sec:driftbursts}

The drift and the bursts are the two departures that survive decoupling. Appendix~\ref{sec:time} measures them. The bursts fall outside the conditions of the threshold theorems, because one event raises the error of many qubits at once. The drift stays inside the conditions as long as the rates remain below threshold, since the theorems need a bound and not a constant rate, but it moves error rates that decoders and projections take as fixed in time. Google discusses both in Ref.~\cite{google2025below}, and neither is resolved for a long computation on a large code. This appendix estimates the effect of each at the code distances that the resource estimates use, and summarizes the published work on calibration, the remedy for the drift.

\paragraph*{The drift.} The logical error of a code of distance $d$ depends on the physical error raised to the power $(d+1)/2$. At distance 27 a shared rise of 2\% in the physical error raises the logical error by a third, and a rise of 10\%, which single detectors show, multiplies it by four. A drift that is harmless at distance 7 is amplified by the distance that is meant to protect against it. The known remedy is recalibration, which Google applies between runs. It finds its logical performance robust to the drift that is present at distance 5 \cite{google2025below}.

\paragraph*{The bursts.} In 2024 Google wrote that the origin of the bursts was unexplained, and it named their mitigation as vital \cite{google2025below}. Two years later it attributes the floor of its stability experiment to bursts of ionizing radiation \cite{eickbusch2026}. That paper reports no measurement that identifies the cause, and the bursts are still present. In the repetition code their rate is a lower limit on the logical error. In these records it is of order one event per hour on 57 qubits, and a burst covers half the chain. On a surface code of distance 25 an event of the same extent covers a few percent of the patch, and whether it causes a logical error there is untested. If bursts come from radiation, their rate grows with the area of the chip, and a machine of a million qubits would have several per second.

\paragraph*{Calibration.} Whether calibration can keep pace with the drift as the machine and the computation grow is an open question, and Google's own papers treat it as one. The optimization of qubit frequencies that precedes each run was demonstrated on 68 qubits and projected to a code of distance 23 on simulated processors drawn from the error model fitted to the 68-qubit data \cite{klimov2024}. That simulation tests the optimizer at a larger size. It cannot show that a larger processor has the same noise. A later proposal steers the control parameters during the run of the code. On hardware it was demonstrated with the logical state prepared afresh in every shot. Steering during a single continuous computation was shown in simulation at distance 3, and its scaling in simulation up to distance 15. The same paper states that drift too fast for the steering must be mitigated in the hardware \cite{sivak2026}. The demand on calibration grows with the code. By the same power, the drift that a code tolerates shrinks in proportion to $1/d$, while the number of parameters to be kept calibrated grows as $d^{2}$. No measurement of the power drawn by calibration at increasing code size is public. I do not pursue the question further here.

\section{The size effect in detail}\label{sec:sizedata}

This appendix gives the figures behind Section~\ref{sec:size} and Table~\ref{tab:size}, in the order of that section.

\paragraph*{The raw trend and the test.} The mean firing probability rises with the distance of the stability patch: 0.058, 0.064, 0.067, 0.071 and 0.073 for distances 3 to 7. Google reports 7.7\%, 8.5\% and 8.7\% at distances 3, 5 and 7 in its memory experiments, against 8.0\%, 8.5\% and 8.6\% in simulation \cite{google2025below}. For the stabilizers kept by the test of identical circuits, a simulation of Google's noise model on the published circuits gives a ratio of 1.000 for every comparison below. The reference model has no leakage, so its ratio of exactly one is established for Pauli noise only. The memory runs of the stability archive supply five patch sizes, and the 105-qubit runs of the below-threshold archive supply distances 3, 5 and 7 \cite{zenodoBelow}. The reinforcement-learning archive supplies distances 3, 5 and 7 under each of its two calibrations \cite{zenodoRL}. Table~\ref{tab:size} in Section~\ref{sec:size} gives the excess for each step. The median over files that it uses removes the transient spikes of single runs, which are frequent in the 2024 data.

\paragraph*{The steps.} On the step from distance 6 to distance 7 all 20 stabilizers show the excess, the two halves of every file give the same 4.1\%, and the four files give 3.4 to 4.5\%. The increases at successive steps are additive. A step of two in distance adds one ring of qubits around the patch. In the 2024 data the first ring raises the firing rate by 1.5\% and the second by 3.3\%, together $4.8\pm0.8\%$, against $5.9\pm3.5\%$ measured directly from distance 3 to distance 7. In the 2026 data the rate rises by $8.1\pm3.0\%$ from distance 4 to distance 7. In the reinforcement-learning data the two rings raise the rate by 2.6\% and 4.8\%, together $7.4\pm0.7\%$, against $7.3\pm1.9\%$ measured directly. The order of the steps is open. The two pairs of patches behind the second step of the 2024 data give 0.8\% and 5.8\%. Google's published averages, compared with its own simulation, give an excess of 3.9\% for the first step and 1.2\% for the second, each $\pm1.3\%$ from rounding. Their total, 5.1\%, agrees with the sum found here. The excess is not confined to the stabilizers next to the added qubits. On the step from distance 6 to distance 7 it is $4.7\pm0.7\%$, $4.4\pm1.2\%$ and $3.0\pm0.5\%$ for stabilizers that lie 2 to 3, 4 to 5, and 6 or more couplings away from the nearest qubit with a changed circuit. On the step from distance 5 to distance 7 of the reinforcement-learning data it is $4.5\pm0.7\%$, $5.3\pm1.0\%$ and $4.8\pm1.1\%$ at the same three ranges of distance. Over all comparisons the excess is uncorrelated with the number of added qubits within four to eight couplings of the stabilizer (correlation coefficient 0.1 in the 2026 data, $-0.3$ in the 2024 data).

\paragraph*{Variation between runs.} Patches of different sizes were run at different times. In the 2026 data the rate of a single stabilizer varies between runs by 0.3\%, and a patch average by 0.15\%. In the 2024 data single runs show transient spikes, and the ratio for one stabilizer varies between files by a median of 2.8\%, so the table uses the median over files. In the 2026 and the 2024 data the excess is positive in 94 of the 101 comparisons of Table~\ref{tab:size}, which cover 63 stabilizer positions, and in 24 of the 28 pairs of patches. Of these 101 it is individually significant in 64 and significantly negative in one. In the reinforcement-learning data it is positive in 86 of 88 comparisons, which cover 48 positions, and in 23 of 24 pairs. Drift between runs does not account for this.

\paragraph*{Position on the chip.} The size of the excess depends on position on the chip. It ranges from zero to 13\% between stabilizers, and the same stabilizers show a large excess in every comparison. The excess correlates with the $x$ coordinate of the stabilizer, with a correlation coefficient of 0.62 in the 2026 data and 0.60 in the 2024 data: for $x\geq7$ it averages 5.9\% against 1.7\% in the 2026 data, and 3.4\% against 0.9\% in the 2024 data. On the 16 coordinates that the two archives share, the two sets of excesses agree with a correlation coefficient of 0.49. In the reinforcement-learning data the correlation coefficient with $x$ is 0.55, and the excess for $x\geq7$ averages 5.6\% against 2.6\%. The pattern is a property of the device, or of its design, that repeats in data published two years apart.

\paragraph*{The missing control.} One control is unavailable. The same stabilizer in two patches of equal size would measure the variation from patch to patch at a fixed size, through calibration or through time. In none of the three archives do two patches of equal size share a stabilizer whose circuit is identical within two couplings. For the 2024 and the 2026 data Google's papers do not say whether the small patches reuse the calibration of the largest one. In the reinforcement-learning data the small patches do reuse it: one set of control settings serves all the patches \cite{sivak2026}, and the excess is as large there. The position pattern repeats across the three archives, which makes an accident of calibration unlikely.

\paragraph*{After the tuning.} After the tuning by reinforcement learning the three steps give $2.6\pm0.5\%$, $3.1\pm0.5\%$ and $5.1\pm2.3\%$, and the excess is positive in 74 of 88 comparisons and in 23 of 24 pairs of patches. Paired by stabilizer, the tuning changes the excess by $0.0\pm0.2$ percentage points for the step from distance 3 to distance 5, by $-1.7\pm0.2$ for the step from distance 5 to distance 7, and by $-2.2\pm0.6$ for the step from distance 3 to distance 7. The circuits are identical under the two calibrations. Under either calibration the excess shows no trend with the length of the run between 10 and 150 cycles.

\paragraph*{By patch.} In the reinforcement-learning data the step from distance 5 to distance 7 gives $7.1\pm1.0\%$ and $7.8\pm0.9\%$ for the patches centered at $(6,5)$ and $(8,7)$, and $1.7\pm0.2\%$ and $2.6\pm0.5\%$ for those centered at $(4,7)$ and $(6,9)$. The tuning lowers each of the four by 1.5 to 1.9 points, to $5.5\pm0.8\%$ and $5.9\pm0.8\%$ in the first two and to $0.2\pm0.2\%$ and $0.6\pm0.3\%$ in the other two. From distance 3 to distance 7 the corner patches give 8.5 and 14.7\% on the first side and 2.4 and 3.5\% on the second, and after the tuning 6.2 and 14.4\% against $-0.3$ and 0.1\%. Figure~\ref{fig:patches} shows the eight values on the chip. The 2024 data give 5.8\% at $(8,7)$ and 0.8\% at $(6,9)$ for the step from distance 5 to distance 7, and 12.0\% and $-0.2\%$ from distance 3 to distance 7 at the positions of the 14.7 and of the 3.5. The archives differ in the state of the hardware. The firing rates of the 36 distance-7 stabilizers that touch four data qubits have a correlation coefficient of 0.85 between the 2026 and the reinforcement-learning data, and of 0.0 to 0.1 between the 2024 data and either. The three archives thus cover two states of the hardware, on one chip or on two, and the excess keeps its place in both, whatever the quality of the single qubits. A condition common to the whole chip, such as its temperature, does not account for the part that the tuning leaves. Equation~(\ref{eq:design}) applies region by region: for the two patches that keep 5.5 and 5.9\% the limit is distance 18 to 19 and the lowest logical error about $2\times10^{-4}$ per cycle, and the region with the largest rise that a code must use sets the limit of the code. The rise of a region also depends on the size. After the tuning the corner patch at $(6,3)$ rises by $0.7\pm0.6\%$ toward distance 5, on two stabilizers, and the distance-5 patch that contains it by $5.5\pm0.8\%$ toward distance 7; under the traditional calibration the two steps are 0.9 and 7.1\%.

\paragraph*{The type of the added errors.} For every stabilizer I estimate, from the covariance of its detection events with those of its eight neighbors and with its own, the probability of five kinds of joint event: the same stabilizer in two successive cycles, two neighboring stabilizers in the same cycle, of which there are two kinds by their separation, and the same two kinds of pair in successive cycles. A simulation of the published distance-5 circuit with independent errors gives the response of the five to each cause. More error after the two-qubit gates raises all five. More error on the idle data qubits during readout, which a longer cycle would bring, raises only the pairs within one cycle. More readout error raises only the same stabilizer in successive cycles. I fit the measured change of the five, from the distance-5 patch to the distance-7 patch of the reinforcement-learning data, to these three responses with non-negative weights, over the eight run lengths. In the two patches with the large excess the firing rate rises by 4.7 to 6.0 $\times10^{-3}$. The fit assigns 5.4 to 7.1 of it to the gates, 0.4 to 3.1 to readout and 0 to 0.9 to the wait, under both calibrations. The parts add up to more than the rise, so some of the added faults fire more than two stabilizers. The probability that a stabilizer fires again two cycles later, which leakage that outlasts a cycle would raise, changes by 0.02 to 0.04 $\times10^{-3}$ in one of the two patches and by 0.3 to 0.4 in the other. The circuit files carry no durations, so they cannot show whether the larger patch ran a longer cycle; this test excludes a longer wait as the main cause, and long-lived leakage with it. The test rests on this one archive and on a simulation with depolarizing errors of fixed strength, whose levels of the five probabilities lie within a factor of 1.6 of the measured ones.

\paragraph*{Joint failures.} Between the distance-6 and the distance-7 patch the covariance of adjacent stabilizers, which counts the faults on the qubits they share, rises by 3.8\%, and by 2.6\% between distance 5 and distance 7 in the 2024 data, in step with the firing rate. The covariance of distant stabilizers stays the same: 42.2 and 42.6 $\times10^{-6}$ in the same round in the 2026 data, 38.4 and 35.7 in the 2024 data, and the sum over all lags does not rise either. These values come from the memory runs. Appendix~\ref{sec:space} gives 19.0 for another set of pairs, the 750 at least six lattice steps apart in a stability run, and the values here are close to the 39 of Table~\ref{tab:space} at 4.2 to 5.2 lattice units. A larger code raises the error rate of each qubit and adds no measurable correlation between distant qubits. The firing rate rises from 0.0694 to 0.0723 in the 2026 comparison and from 0.0787 to 0.0819 in the 2024 comparison. A shared random phase that produced the whole of that excess would add twice its square, 16 and 20 $\times10^{-6}$, to the covariance of every pair. The measured changes are $0.4\pm1.8$ and $-2.7\pm3.0$, which excludes such a disturbance as the whole cause at nine and at seven standard errors and limits it to about half of the excess. A steady shared cause adds no covariance, and this test cannot detect it.

\paragraph*{Comparisons left out.} Two comparisons do not pass the test of identical circuits, and I exclude both. In the 2026 data the distance-5 circuits apply two of the four two-qubit gates of each stabilizer in a different order from the distance-6 and distance-7 circuits. In the 2024 data the archive mixes two versions of the cycle, with 11 and 12 moments, across patches of all sizes, and I compare patches only within one version. The step from distance 3 to distance 4 gives $5.8\pm5.2\%$ on 8 stabilizers, which is too imprecise to count for or against the effect.

\paragraph*{The stability experiment.} The stability experiment gives a weaker indication of the same kind. The amplitude of the slow term in the fit of Table~I of Ref.~\cite{eickbusch2026}, divided by the area $d^{2}$ of a patch of distance $d$, is 4.2, 4.3, 6.7, 7.2 and 5.8 $(\times10^{-5})$ for $d=3$ to $7$, where a size-independent noise would give a constant. It rises up to $d=6$ and falls at the last step.

\paragraph*{The projection.} The rate averaged over the chip is 2.5 to 4\% per ring. By region of the chip the rate per step runs from about 1\% to about 6\%. The model takes the logical error at distance $d$ as the physical error at that size, relative to threshold, raised to the power $(d+1)/2$, and it is calibrated so that its own suppression factor over distances 3 to 7 equals the measured 2.14. The logical error then stops falling between distance 24 and 36, and its lowest value is $7\times10^{-5}$ to $9\times10^{-6}$ per cycle. From distance 19 the logical error can still be lowered by a factor of 1.3 to 5.7 in total, which is less than a decade.

\paragraph*{The projection at the distances of the resource estimates.} Reference~\cite{google2025below} reports a suppression factor of 2.14, which places the physical error a factor of 2.14 below threshold. If the error per stabilizer keeps rising by 2.5 to 4\% per ring, the logical error at distance 25 is 12 to 49 times the one projected with a constant factor of 2.14, and at distance 29 it is 34 to 270 times. Google's fits of the logical error against the detection probability show about 80\% of the ideal exponent \cite{google2025below}. With that exponent the figures are 7 to 22 and 17 to 89. Distance 25 is the distance of the computing qubits in the most recent estimate for factoring a 2048-bit RSA integer \cite{gidney2025}, and distance 27 that of the estimate before it \cite{gidney2021}. Distance 29 is the distance of the repetition code in these records. Both projections extrapolate from distance 7. The standard one assumes a physical error that is independent of the size of the code, which the data from distance 3 to distance 7 contradict in three sets of runs. The one given here extends the trend in those data.

\paragraph*{A rise that stops.} If the rise stops 10\% above its value at distance 7, the logical error at distance 25 is about twice the projected one, and if it stops 25\% above, 9 to 12 times. At the measured rate of about 3\% per ring the rise reaches 10\% by distance 13 and 25\% by distance 22, so the standard projection holds within a small factor only if the rise stops within about three rings beyond distance 7.

\section{Known cooling limits and other remedies}\label{sec:remedies}

This appendix places the limit set by decoupling among the published thermal limits of the refrigerator, and reviews the control electronics inside the cryostat that could lower the heat of each pulse.

\paragraph*{Known limits.} The refrigerator is known to set limits. A thermal model of dense microwave wiring puts the practical limit of one architecture near 140 qubits \cite{wiring2025}. A fuller model counts the wiring, the amplifiers and the heat of repeated error-correction cycles, without separating decoupling. It finds about 144 qubits on the reference refrigerator and about 4{,}700 on the larger one with the best wiring and amplifiers of that study \cite{shresthamali2026}. It counts two single-qubit pulses per qubit in each cycle and no echo pulses. An earlier estimate set the drive power of a surface-code factoring machine against the cooling power of a dilution refrigerator, also without decoupling \cite{ikonen2017}. Decoupling alone allows 9{,}000 to 90{,}000 qubits on the reference refrigerator and 140{,}000 to 420{,}000 on the larger one, so today other sources of heat exhaust the refrigerator first, and decoupling is one part of the total load. The roadmaps answer the wiring limit with lines shared among qubits. The heat of decoupling is a different matter. With dissipative attenuators every pulse is dissipated at the cold stages, however many lines deliver the pulses, so sharing lines does not reduce it.

\paragraph*{Control inside the cryostat.} Control electronics inside the cryostat exist at an early stage. Superconducting digital logic placed next to the qubits generates the single-qubit pulses at the coldest stage. One such controller has run five transmons with single-qubit fidelities above 99.5\% \cite{jordan2026}. Its heat at the mixing chamber is a calculated figure, 3.25~nW per qubit, and its clock, its flux pulses, its two-qubit gates and its readout still came from room temperature through attenuated lines. A mixer in a lower-power logic family has driven one transmon \cite{mukai2026}. Its dissipation is simulated at 111~pW per qubit, and the heat load measured at the mixing chamber was 13.6~$\mu$W, from the wiring that delivers its drive signal. For comparison, the decoupling pulses of the attenuated design leave about 0.22~nW per qubit at the mixing chamber. At the calculated and simulated figures, the first controller allows about 6{,}000 qubits on the reference refrigerator, fewer than the limit set by decoupling, and the second about 170{,}000, two to nineteen times more. Neither figure has been measured, and neither experiment applied decoupling.

Moving all the control inside the cryostat is a development program of its own. The five-qubit demonstration \cite{jordan2026} stands roughly where the transmon stood in 2014, when a processor of five qubits ran with an average single-qubit fidelity of 99.92\% and a two-qubit fidelity of up to 99.4\% under room-temperature control \cite{barends2014}. The transmon needed ten years from there to the 105 qubits of these records. The digital controller has an advantage that the transmon lacked, since the qubits and their fabrication are now mature. It also has more to deliver than the 2014 device: the clock, the flux control, the two-qubit gates and the readout must all move to the cold stage before the removal of the attenuated lines, and each then needs a measurement of its heat.

\twocolumngrid

\end{document}